\documentclass[twocolumn,superscriptaddress,aps,prx]{revtex4-1}

\usepackage{amsmath,amssymb}
\usepackage{graphicx}
\usepackage{dcolumn}
\usepackage{bm}
\usepackage{multirow}
\usepackage{textcomp}
\usepackage{url}
\usepackage{enumitem}
\usepackage{float}
\usepackage[dvipsnames]{xcolor}
\usepackage[colorlinks=true, allcolors=blue!80!black!]{hyperref}
\usepackage{orcidlink}

\usepackage[T1]{fontenc}
\usepackage{newtxtext}
\usepackage{newtxmath}
\begin{document}

\title{Are Four-Nucleon Forces Negligible in \textit{Ab Initio} Nuclear Calculations?}

\author{X. Zhen\,\orcidlink{0009-0000-1806-4123}}
\affiliation{School of Physics, and State Key Laboratory of Nuclear Physics and Technology, Peking University, Beijing 100871, China}
\author{R. Z. Hu\,\orcidlink{0009-0002-8797-6622}}
\affiliation{School of Physics, and State Key Laboratory of Nuclear Physics and Technology, Peking University, Beijing 100871, China}
\author{J. C. Pei\,\orcidlink{0000-0002-9286-1304}}\email[]{peij@pku.edu.cn}
\affiliation{School of Physics, and State Key Laboratory of Nuclear Physics and Technology, Peking University, Beijing 100871, China}
\affiliation{South China Center for Particle and Nuclear Physics, Southern Center for Nuclear-Science Theory (SCNT), Institute of Modern Physics, Chinese Academy of Sciences, Huizhou 516000, China}
\author{F. R. Xu\,\orcidlink{0000-0001-6699-0965}}\email[]{frxu@pku.edu.cn}
\affiliation{School of Physics, and State Key Laboratory of Nuclear Physics and Technology, Peking University, Beijing 100871, China}
\affiliation{South China Center for Particle and Nuclear Physics, Southern Center for Nuclear-Science Theory (SCNT), Institute of Modern Physics, Chinese Academy of Sciences, Huizhou 516000, China}

\date{\today}

\begin{abstract}
We report the first study of in-medium many-body correlations induced by chiral four-nucleon forces (4NFs) at N$^3$LO.
The attractive contributions of 4NFs at the Hartree-Fock level compete with repulsive many-body correlations, which are strongly enhanced by the three-nucleon background in symmetric nuclear matter, resulting in a small net attraction in pure neutron matter but a non-negligible net repulsion in symmetric nuclear matter.
The total 4NF contributions become increasingly significant at higher densities, increasing the pressure  of symmetric nuclear matter by up to $38\%$ near twice saturation density and softening the symmetry energy at suprasaturation densities.
Our findings demonstrate the need to consider 4NFs in quantitative comparisons between microscopic predictions for dense nuclear matter and constraints from heavy-ion collisions.
\end{abstract}

\maketitle

\textit{Introduction.---}
Nuclear forces emerge from quantum chromodynamics in its low-energy, non-perturbative regime~\cite{Beane2011,Aoki2020,Ishii2007}.
Chiral effective field theory ($\chi$EFT), pioneered by S.~Weinberg in the 1990s~\cite{Weinberg1990,Weinberg1991,Weinberg1992,Epelbaum2009,Machleidt2011,Epelbaum2012}, provides a systematic framework for describing nuclear forces and underpins modern \textit{ab initio} nuclear calculations~\cite{Navratil2009,Hagen2014,Lynn2019,Soma2020,Hergert2020,Drischler2021,Machleidt2024}.
Many-nucleon forces arise naturally within the chiral expansion~\cite{vanKolck1994,Hebeler2021}, and the complete set of interaction operators through next-to-next-to-next-to-leading order (N$^3$LO) has been derived~\cite{Ordonez1994,Kaiser1997,Epelbaum1998,Entem2003,Epelbaum2005,Entem2015a,Epelbaum2002,Bernard2008,Krebs2012,Cirigliano2025,Epelbaum2006,Machleidt2024}, enabling their systematic inclusion in nuclear many-body calculations.
Extensive studies have established the essential role of three-nucleon forces (3NFs), which first appear at next-to-next-to-leading order (N$^2$LO)~\cite{vanKolck1994,Epelbaum2002}, in nuclear binding energies~\cite{Navratil2007,Hagen2012,Hergert2013,Binder2014,Lynn2017,Maris2021,Jiang2020,Hu2026Texas,Huther2020} and the saturation properties of nuclear matter~\cite{Bogner2005,Hebeler2011,Carbone2013,Kohno2013,Hagen2014Matter,Coraggio2014,Sammarruca2018,Drischler2019}.
In contrast, the role of four-nucleon forces (4NFs) in nuclear many-body systems remains largely unexplored. Quantifying their contributions is essential for testing the hierarchy of nuclear forces predicted by $\chi$EFT.

Four-nucleon forces first appear at N$^3$LO~\cite{Epelbaum2006,Epelbaum2007}. Compared with 3NFs, they have received far less attention owing to formidable computational challenges.
The 4NF contribution beyond the mean-field level in finite nuclei has only been investigated for $^{4}$He~\cite{Schulz2018}, which provides additional binding energy of the order of a few keV.
Small 4NF contributions to light nuclei, however, do not necessarily imply negligible effects in heavy nuclei and nuclear matter as the mass number increases~\cite{Yang2023,Roth2011}.
For infinite nuclear matter, studies of 4NFs have been restricted to the Hartree--Fock (HF) level~\cite{Kaiser2012,Drischler2019,Tews2013,Kruger2013Matter,Kaiser2016,Drischler2016}, where their small contributions have led to their omission from most calculations~\cite{Carbone2013,Kohno2013,Hagen2014Matter,Sammarruca2018,Keller2023,Drischler2026,Zhen2025,Hu2026FCIQMC,Zhen2026RDM}.
Similarly, the small HF contributions do not necessarily imply negligible effects beyond the mean field, particularly in strongly correlated nuclear systems~\cite{Hu2026FCIQMC,Vidana2011,Xu2013,Bytautas2008}.
Experience with 3NFs suggests that many-nucleon forces can become increasingly important with density~\cite{Carbone2013,Kohno2013,Sammarruca2018}, raising questions about the role of correlations induced by 4NFs in nuclear saturation and the high-density equation of state (EoS).
While neutron-star observations constrain the properties of dense neutron-rich matter~\cite{Hebeler2010,Abbott2018GW170817,Tews2018GW170817,Capano2020,Essick2020,Huth2022,Chen2023Sound}, heavy-ion collisions at intermediate energies provide a terrestrial probe of near-symmetric nuclear matter at suprasaturation densities~\cite{Sturm2001,Fuchs2001,Danielewicz2002,LeFevre2016,Wang2018Flow,Huth2022,Oliinychenko2023,Mohs2025}.
The generally stronger many-body correlations in symmetric nuclear matter (SNM) than in pure neutron matter (PNM) raise the question of whether 4NFs play qualitatively different roles in these two systems~\cite{Vidana2015,Hu2026FCIQMC}.
Quantifying these in-medium correlations is therefore essential for assessing whether neglecting 4NFs is justified.

In this Letter, we address these open problems by performing the first analysis of in-medium correlations induced by 4NFs in infinite nuclear matter, based on third-order many-body perturbation theory [MBPT(3)]~\cite{Goldstone1957,Shavitt2009,Bogner2009} and the in-medium similarity renormalization group truncated at the two-body level [IMSRG(2)]~\cite{Tsukiyama2011,Hergert2016,Zhen2025}.
The 4NF contribution is evaluated within the normal-ordered two-body (NO2B) approximation.
Our calculations include all two-, three-, and four-nucleon interactions through N$^3$LO, within the standard pion-full Weinberg power counting scheme.
The 4NFs are regularized using a nonlocal regulator analogous to that employed for the 3NFs.
The 3NF parameters are constrained by few-body calculations and the empirical saturation region.
We compare the perturbative and non-perturbative predictions for the effects of 4NF-induced many-body correlations on the EoS at densities up to twice the saturation density $\rho_0$.
A M\"obius decomposition is employed to disentangle the individual and mixed contributions of different many-nucleon forces.
To assess the impact of 4NFs at suprasaturation densities, we calculate the pressure of both PNM and SNM using chiral interactions with cutoffs of 450 and 500 MeV.

\textit{Method.---}
The low-energy constants (LECs) of two-nucleon forces (2NFs) in $\chi$EFT are determined primarily from experimental two-body observables~\cite{Entem2003,Epelbaum2005,Ekstrom2013,Entem2017,Reinert2018}, such as nucleon--nucleon scattering phase shifts and the deuteron binding energy.
The two new LECs of 3NFs arising at N$^2$LO, $c_D$ and $c_E$, are then usually fitted to three- or many-body observables~\cite{Hebeler2011,Ekstrom2018,Drischler2019,Huther2020,Hu2026LNL}, such as the binding energies or radii of $^3$H or $^4$He, or the saturation properties of nuclear matter, while keeping the 2NFs fixed.
Alternative strategies jointly optimize 2NFs and 3NFs~\cite{Jiang2020,Hu2026Texas} but are not considered here.
In this work, we adopt the N$^3$LO 2NFs of the Entem--Machleidt--Nosyk (EMN) family~\cite{Entem2017} with cutoffs $\Lambda=450$ and $500$~MeV.
The LECs $c_D$ and $c_E$ are first constrained by the triton binding energy using a three-body Faddeev solver in a plane-wave basis~\cite{Faddeev1961,Bayegan2008}.
We then employ computationally efficient many-body methods, including many-body perturbation theory up to third order and the ladder approximation to coupled-cluster doubles (CC$_{\rm ladd}$)~\cite{Baardsen2013,Hagen2014Matter}, to calculate the EoS of SNM along the triton-constraint curve. The empirical saturation region~\cite{Drischler2016Sat,Bertsch2017,Drischler2019} provides a second constraint for determining the parameter values used in this work. The calibration includes the full 3NF operator structures through N$^3$LO together with the corresponding 2NFs. For each cutoff, we select the best pair of $c_D$ and $c_E$ values and hold them fixed in all subsequent many-body calculations, including those with 4NFs.

The leading 4NFs at N$^3$LO do not introduce additional independent LECs~\cite{Epelbaum2006} and are included using a nonlocal four-body regulator established in previous studies~\cite{Tews2013,Kruger2013Matter}, with the same cutoff and exponent as that used for the 3NFs.
Therefore, our Hamiltonians contain the complete two-, three-, and four-nucleon interactions through N$^3$LO.
A longstanding issue with N$^3$LO 3NFs is that the regularization used to derive the potential is inconsistent with a finite cutoff used to solve the Schr\"odinger equation, which breaks the chiral symmetry~\cite{Epelbaum2020,Krebs2020,Krebs2024a,Krebs2024b}. In this work, we still use the potential derived within the dimensional regularization scheme, but the many-body framework is general and applicable to potentials constructed from symmetry preserving cutoff regularization~\cite{Krebs2024a,Krebs2024b}.
The fitted values used in this work are $(c_D, c_E) = (3.74, -0.79)$ for $\Lambda = 450$ MeV, and $(c_D, c_E) = (1.73, -1.70)$ for $\Lambda = 500$ MeV.
Further details of the calibration and regulator-dependence tests are provided in the \hyperref[sec:end_matter]{End Matter}.

For nuclear matter calculations, we impose periodic boundary conditions and fill the five lowest spherical shells in momentum space, corresponding to 66 neutrons for PNM and 66 neutrons plus 66 protons for SNM.
This setup has been widely used in nuclear matter studies, where finite-volume effects have been found to be reasonably well controlled~\cite{Baardsen2013,Hagen2014Matter,Zhen2025,Hu2026FCIQMC,Zhen2026RDM,Gandolfi2009,Lovato2011,Roggero2014,Arthuis2023,Marino2023,Butler2024,Marino2024,Marino2026,Cook2026}.
We employ the NO2B approximation for both 3NFs and 4NFs in MBPT(3) and IMSRG(2), which serve as representative perturbative and non-perturbative approaches, respectively.
Evaluating the contractions required for the NO2B approximation of 4NFs is computationally demanding.
Here, we make these contractions tractable in nuclear matter by combining analytic spin--isospin reduction, cached momentum-space intermediates, and automatically generated vectorized kernels, as detailed in the \hyperref[sec:end_matter]{End Matter}.
In all calculations, the single-particle momentum-space basis is enlarged until adding the next momentum shell changes the correlation energy by less than $0.1\%$.
A typical basis for SNM contains 2060 single-particle states.

\begin{figure}
    \centering
    \includegraphics[width=1.0\linewidth]{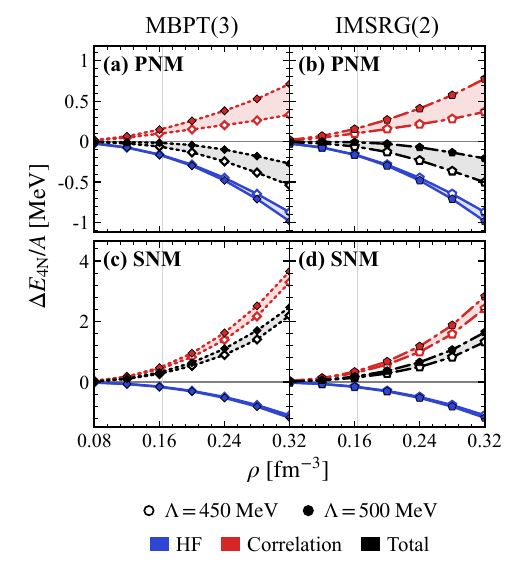}
    \caption{Four-nucleon contributions to the energy per particle, $\Delta E_{\rm 4N}/A$, in PNM (top row) and SNM (bottom row), calculated using MBPT(3) (left column) and IMSRG(2) (right column) with N$^3$LO chiral interactions. Blue and red curves show the changes in the HF and correlation energies induced by adding 4NFs, respectively, while black curves show their sum as a total effect. Open and filled markers correspond to $\Lambda=450$ and $500$ MeV, respectively, and shaded bands span the two cutoff results. The vertical gray lines indicate the empirical saturation density, $\rho_0=0.164\,\mathrm{fm}^{-3}$.}
    \label{fig:first}
\end{figure}

\begin{figure*}[htbp]
    \centering
    \includegraphics[width=1.0\linewidth]{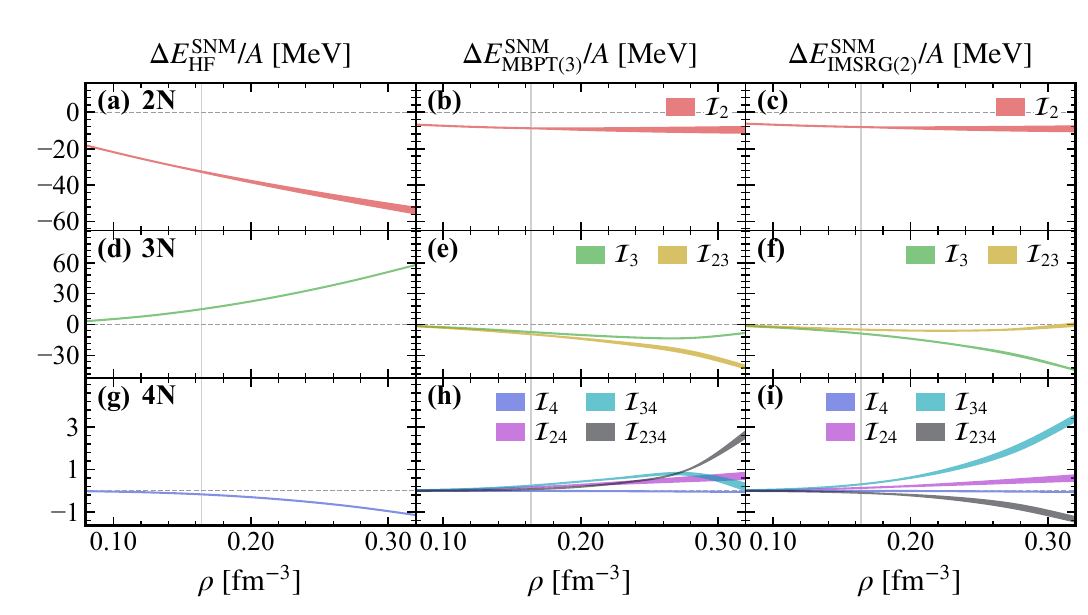}
    \caption{M\"obius decomposition of the energy per particle in SNM with N$^3$LO chiral interactions. The left column shows HF interaction contributions, while the middle and right columns show correlation-energy components from MBPT(3) and IMSRG(2), respectively. Rows group the components by the highest force rank involved: 2N, 3N, and 4N from top to bottom. Shaded bands span the results for $\Lambda=450$ and $500$ MeV. Vertical gray lines indicate $\rho_0=0.164\,\mathrm{fm}^{-3}$.}
    \label{fig:second}
\end{figure*}

\textit{Results.---}
We first examine the magnitude of the 4NF contributions to the many-body system. We define the energy difference
\begin{align*}
    \Delta E_{\rm 4N} \equiv E({\rm 2N+3N+4N}) - E({\rm 2N+3N}),
\end{align*}
which quantifies the total change in the nuclear matter energy when 4NFs are included in the many-body calculation.
In Fig.~\ref{fig:first}, we show the contributions of 4NFs to the energy per particle, $\Delta E_{\rm 4N}/A$, in PNM and SNM, calculated using MBPT(3) and IMSRG(2) with N$^3$LO chiral interactions.
Unless specified, the shaded bands in all figures span the results obtained with two different cutoffs.
Consistent with previous studies, we find similarly small HF contributions from 4NF in both PNM and SNM, with $|\Delta E_{\rm 4N}^{\rm HF}|/A$ remaining below $0.5$ MeV at $\rho_0$ and below $1.5$ MeV at $2\rho_0$.
In SNM, the correlation energies induced by 4NFs grow more rapidly with density and exceed the attractive HF contributions in magnitude.
Consequently, the net 4NF contributions remain attractive in PNM but become repulsive in SNM.
This qualitative difference highlights the importance of many-body correlations and cannot be captured by HF calculations alone.
These features are consistent between MBPT(3) and IMSRG(2) and persist for both cutoffs, indicating that the findings are relatively robust.
Relative to the magnitude of the total energy per particle, the 4NF contributions also increase overall with density.
Near $\rho_0$, their maximum relative magnitudes are $0.35\%$ in PNM [MBPT(3), $\Lambda=450$ MeV] and $1.50\%$ in SNM [MBPT(3), $\Lambda=500$ MeV], indicating small, subleading effects.
Near $2\rho_0$, however, the maximum relative magnitudes increase to $1.27\%$ in PNM and $14.57\%$ in SNM, both obtained with MBPT(3) at $\Lambda=450$ MeV.
These results indicate that 4NFs can have a non-negligible impact on the EoS of dense nuclear matter.

The net contributions of 4NFs cannot be interpreted simply as the effects of 4NFs acting in isolation, owing to the interplay among different many-nucleon forces in the medium.
Therefore, it is important to understand how 4NFs reshape many-body correlations in nuclear matter.
In particular, the in-medium scattering processes induced by 4NFs are modified by the background of two- and three-nucleon forces.
In correlated many-body calculations, the contributions of 2NFs, 3NFs, and 4NFs are not simply additive, motivating us to use a M\"obius decomposition~\cite{Rota1964,Chen1990,LiChen1995,Barker2026} to analyze their interplay in the medium.
At fixed density and interaction parameters, let $E(S)$ denote the energy calculated with Hamiltonian $H(S)=T+\sum_{n\in S}V_{nN}$, where $S\subseteq\{2,3,4\}$ specifies the included forces.
The M\"obius components are defined by
\begin{align}
    I_S=\sum_{B\subseteq S}(-1)^{|S|-|B|}E(B),
    \qquad E(S)=\sum_{B\subseteq S}I_B,
\end{align}
where $|S|$ is the number of elements in $S$ and $E(\varnothing)$ is the free kinetic energy.
For example, the net contribution of 4NFs on the two- and three-nucleon background can be decomposed as
\begin{align}
    \Delta E_{\rm 4N}
    &=E(\{2,3,4\})-E(\{2,3\}) \nonumber\\
    &=I_4+I_{24}+I_{34}+I_{234}.\label{eq:de4n}
\end{align}
Here, $I_4=E(\{4\})-E(\varnothing)$ represents the contribution of 4NFs acting alone, while $I_{24}$ and $I_{34}$ describe their non-additive interplay with 2NFs and 3NFs, respectively.
The remaining term $I_{234}$ captures the interplay involving all three force components that cannot be reduced to single-force or pairwise terms.
This decomposition has been widely used to disentangle non-additive contributions and elucidate their underlying physical mechanisms~\cite{Stoll1992,Xantheas1996,Rigol2006,ChenLi2010,Zimmerman2017,Eriksen2017}.
In this work, we apply it to the correlation energy, $\Delta E_{\rm MBPT(3)/IMSRG(2)}(S)=E_{\rm MBPT(3)/IMSRG(2)}(S)-E_{\rm HF}(S)$, while the HF energies are exactly additive and identical for both methods.

In Fig.~\ref{fig:second}, we show the M\"obius decomposition of the energy per particle in SNM with N$^3$LO chiral interactions.
The left column shows the additive HF contributions of 2NFs, 3NFs, and 4NFs, which are attractive, repulsive, and attractive, respectively.
The total HF energy is dominated by a strong cancellation between the 2NF and 3NF contributions.
Near $2\rho_0$, the 3NF contribution becomes comparable in magnitude to the 2NF contribution, while the 4NF contribution remains subleading.
The middle and right columns show the decomposed correlation-energy components obtained with MBPT(3) and IMSRG(2), respectively.
The pure 2NF contributions, $\mathcal{I}_2$, are attractive and exhibit relatively weak dependence on the many-body method and density.
By contrast, the contributions involving 3NFs and 4NFs show strong density dependence.
As shown in panels (e) and (f), the total 3NF contributions to the correlation energy, $\mathcal{I}_3+\mathcal{I}_{23}$, are similar in MBPT(3) and IMSRG(2) and can exceed the 2NF contributions in magnitude at high densities, as is also seen at the HF level.
However, the individual M\"obius components associated with 3NFs differ significantly between the two methods: at high densities, the mixed 2N--3N component $\mathcal{I}_{23}$ dominates in MBPT(3), whereas the pure 3NF component $\mathcal{I}_3$ dominates in IMSRG(2).

A similar pattern emerges for the 4NF contributions, as shown in panels (h) and (i).
The total 4NF correlation contributions, shown in Fig.~\ref{fig:first} and decomposed in Eq.~\eqref{eq:de4n}, are similar in both MBPT(3) and IMSRG(2), whereas their individual M\"obius components exhibit increasingly pronounced differences between the two methods as density increases.
Near $2\rho_0$, $\mathcal{I}_{34}+\mathcal{I}_{234}$ accounts for approximately $75$--$86\%$ of the total 4NF correlation energies across the two methods and cutoffs.
Its decomposition, however, differs markedly between the two methods: MBPT(3) is dominated by the repulsive component $\mathcal{I}_{234}$, whereas in IMSRG(2) the large repulsive $\mathcal{I}_{34}$ is partially canceled by an attractive $\mathcal{I}_{234}$.
The pure 4NF component $\mathcal{I}_4$ remains negligibly small, and the mixed 2N--4N component $\mathcal{I}_{24}$ plays a secondary role in both methods.
These results highlight the central role of the 3NF background in enhancing 4NF-induced correlations, and demonstrate that different many-body methods can predict similar net energy contributions while yielding markedly different distributions of in-medium correlations among the many-nucleon force components.

\begin{figure}[t]
    \centering
    \includegraphics[width=1.0\linewidth]{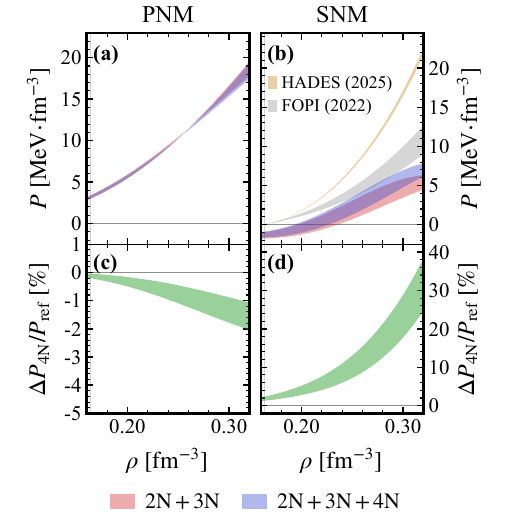}
    \caption{Pressure of PNM (left) and SNM (right) calculated with IMSRG(2) using N$^3$LO chiral interactions. Panels (a) and (b) compare the 2N+3N (red) and 2N+3N+4N (blue) results. Panels (c) and (d) show the relative change of the 4NF contributions with respect to $P_{\rm ref}=P_{\rm 2N+3N}(\rho=0.32\,\mathrm{fm}^{-3})$. The theoretical bands span the $\Lambda=450$ and $500$ MeV results. Orange and gray bands in panel (b) show the $1\sigma$ pressure ranges inferred from transport-model analyses of HADES and FOPI data, respectively. Densities are shown starting at $0.16\,\mathrm{fm}^{-3}$.}
    \label{fig:third}
\end{figure}

Throughout the calculations discussed above, the 4NF contributions to the energy per particle remain smaller than those of 2NFs and 3NFs, consistent with the expected many-nucleon hierarchy~\cite{Epelbaum2009,Machleidt2011,vanKolck1994} of many-nucleon forces in $\chi$EFT.
Near saturation density, which is also characteristic of finite nuclei~\cite{Danielewicz2002}, their small net contributions suggest that neglecting them can be a reasonable approximation for bulk-energy calculations.
However, 4NFs can have a significant effect on the pressure of SNM, as shown by the IMSRG(2) results in Fig.~\ref{fig:third}, with qualitatively similar effects obtained using MBPT(3).
The pressure of nuclear matter at density $\rho$ is given by $P(\rho)=\rho^2\partial(E/A)/\partial\rho$.
Pressures are obtained by analytically differentiating Gaussian-process interpolants of the calculated energies as established by Drischler \textit{et al.}~\cite{Drischler2020GPPRL,Drischler2020GPPRC,BUQEYENuclearMatter} in previous nuclear matter studies.
The pressure of PNM, shown in panel (a), provides important input for neutron-star structure calculations and is indirectly constrained by astrophysical observations~\cite{Abbott2018GW170817,Essick2020}.
Including 4NFs reduces the PNM pressure by up to approximately $2.0\%$ near $2\rho_0$, relative to a reference pressure $P_{\rm ref}=P_{\rm 2N+3N}(\rho= 0.32\ \text{fm}^{-3})$ for each cutoff, showing that net 4NF effects here are negligible, as shown in panel (c).
On the other hand, the pressure of SNM is constrained by heavy-ion collision experiments~\cite{Danielewicz2002,LeFevre2016}. At intermediate beam energies, these collisions compress nuclear matter to densities around and above $2\rho_0$, where pressure gradients drive collective expansion and shape the observed flow. Pressure constraints are then inferred by comparing measured flow observables with semiclassical transport calculations employing different equations of state.
In panel (b), the orange and gray bands show the $1\sigma$ pressure ranges inferred from HADES~\cite{Mohs2025} and FOPI~\cite{Huth2022} data, respectively.
Nevertheless, the calculated saturation points are shifted relative to empirical inputs, limiting a quantitative comparison of the absolute pressures.
As shown in panel (d), including 4NFs increases the SNM pressure by approximately $1.6$--$1.7\,\mathrm{MeV}\cdot\mathrm{fm}^{-3}$ near $2\rho_0$, corresponding to approximately $25\%$ and $38\%$ of the reference pressure for $\Lambda=450$ and $500$ MeV, respectively.
This substantial correlation-driven stiffening demonstrates that 4NFs and their in-medium correlations should be included in quantitative \textit{ab initio} predictions of dense SNM pressure and comparisons with heavy-ion collision constraints, although the remaining discrepancy may also reflect the relative softness of the underlying interaction itself.

\textit{Conclusion.---}
In this Letter, we have presented the first study of in-medium many-body correlations induced by chiral 4NFs in infinite nuclear matter using perturbative MBPT(3) and non-perturbative IMSRG(2) calculations.
A M\"obius decomposition reveals that the 3NF background strongly enhances these correlations, overcoming the attractive contribution at the HF level and giving rise to net repulsion in SNM.
Both MBPT(3) and IMSRG(2) lead to the same conclusion, despite marked differences in the individual contributions.
Despite their subleading energy contributions at the saturation density, 4NFs stiffen the EoS of SNM at higher densities and significantly increase its pressure by up to $38\%$ near $2\rho_0$.
On the other hand, 4NFs slightly decrease the PNM energies and pressure, resulting in a softening of the symmetry energies at suprasaturation densities. 
Unlike 3NFs, which increase the energies of both PNM and SNM, 4NFs exhibit a distinct isospin dependence, suggesting that their effects may not be fully absorbed by refitting the 3NF parameters in \textit{ab initio} calculations.
Our findings demonstrate that the small four-nucleon contributions at the Hartree–Fock level alone cannot justify their omission in quantitative \textit{ab initio} nuclear calculations.

\textit{Acknowledgments.---}
This work is supported by the National Key R\&D Program of China under Grant Nos.~2023YFA1606400 and 2024YFA1610900; the National Natural Science Foundation of China under Grant Nos.~12335007,~12535008,~12475118 and 12647103.
We acknowledge the High-Performance Computing Platform of Peking University for providing computational resources.

\textit{Data Availability.} The data required to reproduce all figures in this work are publicly available in the GitHub repository~\cite{Zhen2026Code}. The complete raw datasets and libraries to calculate four-nucleon forces are available from the corresponding author upon reasonable request.

\bibliographystyle{modified-apsrev4-2}
\bibliography{reference}

\clearpage

\section*{End Matter}
\label{sec:end_matter}

\begin{figure}[htbp]
    \centering
    \includegraphics[width=0.7\linewidth]{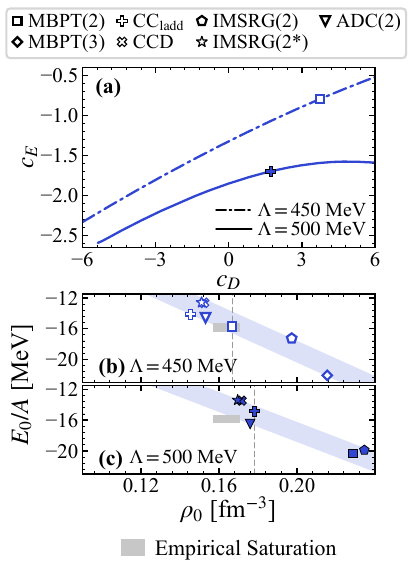}
    \caption{(a) Triton constraints and selected 3NF LECs at N$^3$LO. In panels (b) and (c), we show saturation points from different many-body methods using selected LECs. Blue bands show the method spread and the gray boxes indicate the empirical region. Vertical lines mark the saturation densities obtained with the selected calibration methods.}
    \label{fig:ed1}
\end{figure}

\textit{Interaction calibration.}---As in the main text, the LECs $c_D$ and $c_E$ are calibrated to the empirical saturation properties, subject to the triton binding-energy constraint.
We calculate the EoS of SNM using MBPT(2), MBPT(3), and CC$_{\rm ladd}$, varying $c_D$ and $c_E$ along the triton-constraint curve.
Among candidates within the empirical saturation region, we prioritize MBPT(3) and CC$_{\rm ladd}$ over MBPT(2).
When more than one candidate falls within this region, we select the one closest to its center.
If none of the methods yields a candidate within the region, we select the candidate closest to the region.
The selected parameters and triton-constraint curves for both cutoffs are shown in Fig.~\ref{fig:ed1}(a).

We further examine the transferability of this calibration across different many-body methods.
As shown in panels (b) and (c) of Fig.~\ref{fig:ed1}, the predicted saturation properties exhibit a strong method dependence, with correlated shifts in the saturation density and energy forming a Coester-like band.
These results indicate that method-dependent many-body truncation effects can be partially absorbed into the fitted 3NF LECs, limiting their transferability across methods~\cite{Stroberg2024,Marino2024,Hu2026FCIQMC}.
This method dependence helps explain the overestimated saturation densities in the main text, without altering our conclusions concerning the in-medium effects of 4NFs.

\begin{figure}[htbp]
    \centering
    \includegraphics[width=0.75\linewidth]{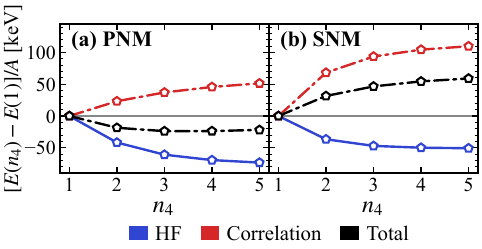}
    \caption{Dependence of the HF, correlation, and total energies per particle on the 4NF regulator exponent $n_4$, relative to $n_4=1$, in (a) PNM and (b) SNM. Calculations use IMSRG(2) at $\rho=0.16$ fm$^{-3}$ and $\Lambda=450$ MeV, with the 2NFs and 3NFs held fixed.}
    \label{fig:ed2}
\end{figure}

\textit{Implementation of 4NFs.---}
We include the seven 4NF topologies $V^x$, labeled by $x\in\{a,c,e,f,k,l,n\}$, at N$^3$LO, together with all particle relabelings~\cite{Epelbaum2006}. Previous HF calculations have revealed substantial cancellations among these topologies~\cite{Kruger2013Matter}, making their complete inclusion essential. Before normal ordering, each matrix element is multiplied by a nonlocal regulator employed in previous studies~\cite{Tews2013,Kruger2013Matter}:
\begin{align}
f_\Lambda&=\exp[-(Q'/\Lambda^2)^{n_4}-(Q/\Lambda^2)^{n_4}],\nonumber\\
Q&=\frac14\left(\sum_{i=1}^4\bm k_i^2-\sum_{i<j}\bm k_i\!\cdot\!\bm k_j\right).
\label{eq:em-regulator}
\end{align}
Here $\bm k_i$ is the incoming momentum of nucleon $i$, and $Q'$ is the same quadratic form evaluated with the outgoing momenta $\bm k'_i$.
The exponent $n_4$ controls the shape of the regulator.
We use $n_4=4$, matching the exponent of the 3NF regulator used in both the calibration and subsequent calculations.
Varying $n_4$ while keeping the 2NFs and 3NFs fixed produces only small energy changes over the densities and regulator choices examined.
As shown in Fig.~\ref{fig:ed2} for $\Lambda=450$ MeV at $\rho=0.16$ fm$^{-3}$, the changes in both the HF and IMSRG(2) correlation energies remain below $110$ keV per particle as $n_4$ varies from $1$ to $5$.

In the following, the labels $p,q,r,s,a,b$ denote single-particle states.
A state $p=(\bm k_p,s_p,t_p)$ is specified by its momentum $\bm k_p$, spin projection $s_p$, and isospin projection $t_p$.
The reference-state occupation numbers $n_p$ are either $0$ or $1$ at zero temperature.
Denoting the regulated, fully antisymmetrized 4NF matrix elements by $W^A$, normal ordering yields~\cite{Roth2012,Hergert2016}
\begin{align}
\Gamma^{(4)}_{pq,rs}&=\frac12\sum_{ab}n_a n_b W^A_{pqab,rsab},\\
f^{(4)}_{pq}&=\frac13\sum_a n_a\Gamma^{(4)}_{pa,qa},\
E^{(4)}=\frac1{12}\sum_{ab}n_a n_b\Gamma^{(4)}_{ab,ab}.\nonumber
\label{eq:no2b}
\end{align}
Here $\Gamma^{(4)}$, $f^{(4)}$, and $E^{(4)}$ are the two-, one-, and zero-body density-dependent contributions from 4NFs, respectively.
The sums run over single-particle states, with the occupation factors restricting the contractions to the occupied Fermi sea. Indices before and after the comma label bra and ket states, respectively.
The residual three- and four-body operators are discarded in the NO2B approximation.

The direct evaluation combines 24 operator relabelings with the 24 terms of the unnormalized antisymmetrizer $\mathcal A_4=\sum_{\pi\in S_4}(-1)^\pi P_\pi$.
Here $S_4$ is the permutation group of four particle labels, $(-1)^\pi$ is the sign of the permutation, and $P_\pi$ permutes all single-particle quantum numbers together.
We perform these permutations and the spectator spin--isospin sums during automatic code generation.
Expansion in Pauli matrices reduces each exchange to open operator chains connecting external legs and closed internal traces, which are evaluated analytically.
We denote the two spectator momenta by $\bm h$ and $\bm h'$.
For spin-unpolarized matter, the internal density matrix at momentum $\bm h$ is $\mathbf 1_\sigma\otimes[n_n(\bm h)P_n+n_p(\bm h)P_p]$, where $\mathbf 1_\sigma$ is the spin identity, $P_n$ and $P_p$ project onto neutron and proton states, respectively, and $n_n$ and $n_p$ are occupations per spin state. The spectator spins are summed analytically, while the external spins remain explicit.
The generated expressions cover all sixteen bra and ket spin combinations for each of the six charge-conserving ordered two-nucleon channels.
In homogeneous infinite matter, momentum conservation fixes $\bm k_s=\bm k_p+\bm k_q-\bm k_r$, leaving the bare kernels dependent on four independent vectors: $\bm k_p-\bm k_r$, $\bm k_q-\bm k_r$, $\bm h-\bm k_r$, and $\bm h'-\bm k_r$. Equivalent momentum transfers, scalar and vector products, and pion propagators are identified and evaluated only once per spectator momentum pair. Terms with identical propagator products are grouped, their numerator polynomials are factored recursively, and common subexpressions are reused across all seven topologies and their real and imaginary parts.
Terms that cancel exactly are removed before compilation, and fixed integer powers are evaluated by multiplication.
The resulting expressions require no runtime permutation loops, spin--isospin algebra, or coefficient-table traversal.

The distinct occupied momenta and their species occupations are cached and reused across external matrix elements.
Denoting the number of these momenta by $N_h$, spectator-exchange symmetry reduces the sum to $N_h(N_h+1)/2$ momentum pairs, with half the weight assigned to diagonal pairs.
Identical single-particle states are already excluded by antisymmetrization.
The spin-independent nonlocal regulator is invariant under separate permutations of the incoming and outgoing particles and can therefore be factored out of the analytic spin--isospin trace.
It is evaluated at the original momenta once per spectator pair, inside the occupied-sea sum, and shared across all topologies. Compiled \texttt{C} kernels process two independent spectator pairs per double-precision single-instruction multiple-data (SIMD) operation and accumulate all seven topology contributions in a single call, without storing any eight-index 4N tensor.
The Message Passing Interface (MPI) distributes two-body momentum--isospin blocks, while OpenMP distributes external matrix elements using thread-local caches and accumulators.
The resulting static library exposes \texttt{qnf\_kernel}, which accepts three independent external momenta, the charge channel and bra/ket spins, occupied momenta and species occupations, $m_\pi^2$, $\Lambda^2$, and $n_4$.
It returns seven complex contractions as fourteen real numbers, with one real--imaginary pair per topology.
A \texttt{Fortran 90} wrapper \texttt{chiral\_4n} supplies the reference-state cache and restores the physical couplings and box normalization for Hamiltonian assembly.
The same contracted interaction is then used by the many-body solvers.

On a single Apple M4 CPU thread, the time required for a complete contraction decreases from $64.5$ to $0.324$~ms for 66 neutrons and from $258.8$ to $0.357$~ms for 66 neutrons plus 66 protons, corresponding to speedups of $199$ and $725$, respectively, over compiled \texttt{C} evaluation of literal permutation sums.
Both implementations include all seven regulated topologies with $N_h=33$ and omit the same coupling and box-normalization factors.
The timings are medians of three passes through four external configurations, excluding compilation and warm-up, with a momentum spacing of $100$~MeV, $m_\pi=138$~MeV, $\Lambda=450$~MeV, and $n_4=4$.
The maximum discrepancy, normalized to the peak magnitude of each nonzero topology over these configurations, is $3.7\times10^{-15}$.
We further validate the implementation against literal sums and an independent particle-pair tensor representation.
These checks cover off-diagonal, zero-transfer, collinear, and coincident momenta, as well as exchange symmetry, Hermiticity, and complete contractions over small Fermi seas.
The HF contributions from each topology also reproduce existing calculations~\cite{Kruger2013Matter} for both PNM and SNM.
These checks validate the analytic reduction and compiled evaluation separately from the NO2B approximation.
The acceleration introduces no angular averaging, interpolation, or stochastic sampling, making the evaluation of 4NF matrix elements exact on a fixed discrete lattice.

\begin{figure}[htbp]
    \centering
    \includegraphics[width=0.78\linewidth]{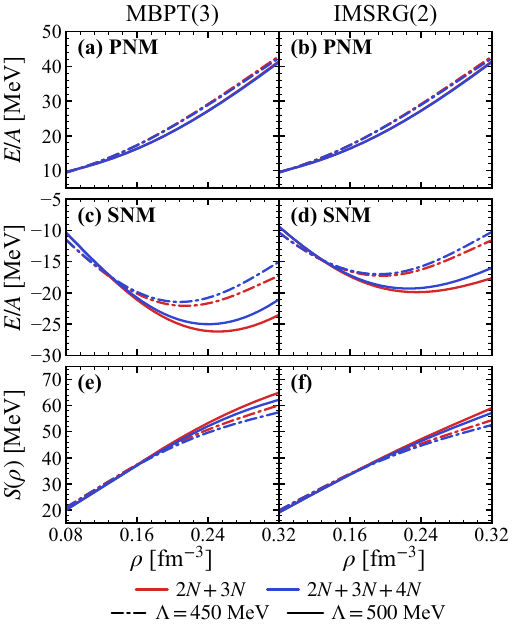}
    \caption{Equations of state calculated by N$^3$LO chiral interactions in this work, for both PNM (the upper row) and SNM (the middle row), together with the corresponding symmetry energies (the lower row). The left and right columns show the MBPT(3) and IMSRG(2) calculations respectively.}
    \label{fig:ed3}
\end{figure}

\textit{Equations of State.---} 
The full calculated N$^3$LO equations of state and corresponding symmetry energies used throughout this work are shown in Fig.~\ref{fig:ed3}. 
Energies obtained with different cutoffs are distinguished in line styles. The differences between the absence or presence of 4NFs are shown in red and blue curves, respectively. 
The overestimated saturation density indicates the method dependence of parameter fittings, as discussed in previous sections.

\end{document}